%% file: main.tex
\documentclass[
    reprint,
    amsmath,
    amssymb,
    floatfix
]{revtex4-2}

\usepackage{graphicx}
\usepackage{dcolumn}
\usepackage{bm}
\usepackage[dvipsnames]{xcolor}
\usepackage[utf8]{inputenc}
\usepackage{hyperref}
\usepackage{booktabs}

\newcommand{\ii}{\mathrm{i}}
\newcommand{\ee}{\mathrm{e}}
\usepackage{upgreek}

\begin{document}

\title{Inverse-designed acoustic scattering through time-varying oscillator dynamics}

\author{E. Paul}
\email{ep564@exeter.ac.uk}
\author{W. C. Wong}
\author{G. J. Chaplain}
\author{J. Li}
\author{S. A. R. Horsley}
\affiliation{Centre for Metamaterials Research and Innovation, Department of Physics and Astronomy, University of Exeter, EX4 4QL, United Kingdom}
\begin{abstract}
\noindent We develop an inverse-design framework for programmable acoustic scattering via controlled time-varying resonator dynamics. For a prescribed scattered waveform, we derive an analytical relation between the time-dependent resonance frequency and damping of a pressure-driven oscillator. Finite-element simulations agree closely with the oscillator model’s predicted transmission response. Experimentally, we apply the framework to design controls for a digital feedback system linking a wall-mounted microphone and loudspeaker in an impedance tube, and measure a reduction in transmitted spectral power in the target frequency band relative to operation with fixed oscillator parameters.

\end{abstract}

\maketitle

\input{intro}

\input{theory}

\input{numerical}

\input{experiment}

\input{conclusion}

\bibliography{bib}

\input{app_num}
\input{app_exp}

\end{document}

%% file: intro.tex
\section{Introduction}
\label{sec:into}

\noindent Controlling sound extends beyond suppressing unwanted noise. For example, ventilation requires sound attenuation without blocking airflow, motivating open acoustic structures that suppress transmission within selected frequency bands \cite{ghaffarivardavagh2019ultra}. In concert halls and auditoriums, the strength, arrival times and spectral content of reflections influence sound clarity and reverberation \cite{barron2009auditorium}. These applications motivate the design of structures with prescribed acoustic scattering responses.
Acoustic metamaterials offer a route to such control through the design of their constituent structures
\cite{cummer2016controlling,ma2016acoustic};
their geometry and arrangement allow reflection,
transmission and dispersion to be tailored, often through
resonances on scales smaller than the acoustic wavelength
\cite{liu2000locally}.
For linear passive structures with fixed geometry and material
properties, however, these responses are set at fabrication.

As has recently been emphasized~\cite{galiffi2022photonics, caloz2019spacetime}, time-modulation of material parameters introduces an additional design
freedom in wave propagation problems.  Temporal modulation breaks time-translation invariance and couples frequency components that otherwise evolve independently in a
linear, time-invariant medium.  Periodic temporal modulation leads to additional Floquet sidebands in the scattered field, separated by integer
multiples of the modulation frequency~\cite{yin2022floquet}.  Suitably designed spatiotemporal modulation can also produce nonreciprocal scattering~\cite{fleury2016floquet,shen2019nonreciprocal,kang2025tunable}, which is otherwise difficult to achieve.  In practice, pressure-based feedback has been used to tune the effective surface mass density and anti-resonance frequency of membrane-type acoustic metamaterials using electrodynamic actuators, although the achievable tuning range is constrained by the actuator dynamics \cite{langfeldt2023controlling}.   A modulated cavity length~\cite{cidlinsky2025time} can also be used to achieve significant signal modulation, although experimental implementations can require
impractical mechanical excursions at the modulation
frequency~\cite{paul2026bound}.

Electronic control provides another route to temporal modulation through e.g. changes in the impedance of an acoustic boundary.
Frequency conversion has been demonstrated by electronically switching the impedance of a membrane mounted across a waveguide, with arrays of these transducers also enabling nonreciprocal mode transitions~\cite{chen2021efficient}.
Scattering from a time-modulated waveguide termination has also been demonstrated using an actively controlled loudspeaker membrane~\cite{mallejac2023scattering}.  In these cases, the controlled membrane spans or terminates the propagation path.  Conversely, a combination of wall-mounted sensors and actuators offers a way to control acoustic transmission without placing a large structure within the wave field~\cite{popa2015active}.

Such active elements have enabled experimental control of wave-packet propagation through local gain--loss responses and nonlocal feedback, without obstructing wave propagation in the `off' state~\cite{wang2025supersonic}.  So-called digitally virtualised acoustic meta-atoms~\cite{cho2020digitally} are active subwavelength elements with a programmable resonance frequency, bandwidth and strength. An array of these elements can be described as an effective medium, with time-varying material parameters~\cite{zhu2023effective}.  Such time-modulated sensor--actuator arrays have demonstrated switching between absorbing and transparent acoustic responses~\cite{popa2025demand}, amplification through nonreciprocal Willis coupling~\cite{wen2023acoustic}, nonreciprocal transmission and absorption~\cite{tan2022realisation}, and the evolution of eigenmodes in coupled acoustic resonators~\cite{wong2025eigenmode}.
These developments raise a design question: how should the feedback vary in time to produce a desired scattered acoustic field?

Inverse design connects a desired response to the system parameters needed to realise it~\cite{dong2024inverse}.  In time-varying systems, the desired scattering response can be achieved by shaping either the incident waveform or the temporal modulation. For prescribed modulation, incident waveform shaping has enabled enhanced absorption and concentration of reflected energy into chosen frequency bands~\cite{hooper2025harnessing}.
Designing the modulation itself has also been demonstrated through analytical reconstruction of time-dependent refractive-index profiles from prescribed scattering responses~\cite{castaldi2026analytic}.  Here we develop an inverse-design framework for acoustic
scattering governed by a pressure-driven oscillator with
time-dependent resonance frequency and damping.  We reconstruct the required oscillator motion from a
prescribed scattered waveform and derive a constraint
on the evolution of these control parameters.
From this, we demonstrate spectral shaping
of a transmitted pulse, confirmed via finite-element simulations.
Experimentally, we implement the oscillator using a wall-mounted
loudspeaker and a separate control microphone in an impedance tube.
Using inverse-designed, bounded sinusoidal controls, we demonstrate reduced transmitted spectral power within a selected frequency band.
The formulation also accommodates prescribed reflected waveforms, offering a route towards programmable acoustic boundaries that tailor the timing and spectral content of echoes.

%% file: theory.tex
\section{Theory}
\label{sec:theory}

\begin{figure}[t]
    \centering
    \includegraphics[width=0.85\columnwidth]{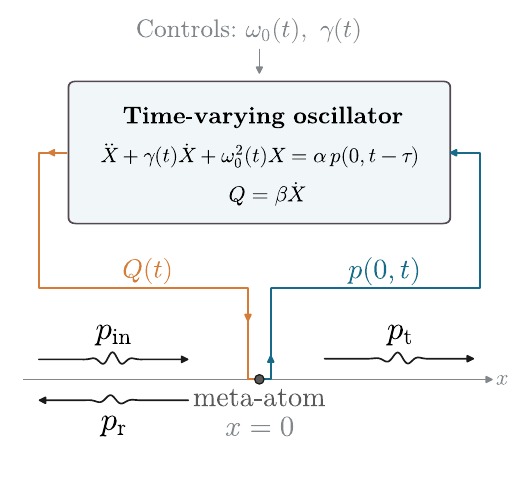}
    \caption{\textbf{Model of the programmable acoustic
        meta-atom:}  An incident wave $p_{\mathrm{in}}$ interacts with the meta-atom, producing reflected and transmitted waves $p_r$ and $p_t$.
        The total local pressure $p(0,t)$ drives an internal
        oscillator with a prescribed, time-modulated resonance frequency
        $\omega_0(t)$ and damping $\gamma(t)$, constant coupling
        $\alpha$, and fixed delay $\tau$. The oscillator generates
        an injected volume velocity $Q=\beta\dot X$, where $X(t)$ and $\dot X(t)$ are its displacement and velocity, respectively, and $\beta$ is a constant coupling coefficient. This flow
        contributes to the outgoing waves and the local pressure,
        closing the acoustic feedback loop. Teal and orange arrows indicate the pressure-input and flow-output signal paths, respectively. Black arrows indicate the propagation directions of the incident, reflected and transmitted waves; the
        horizontal grey line denotes the propagation axis. 
        }
    \label{fig:theoretical_framework}
\end{figure}

\noindent We model the programmable acoustic meta-atom as a pressure-driven internal oscillator coupled to a duct through a localised monopole volume-velocity source (Fig.~\ref{fig:theoretical_framework}). Sensing and actuation are initially co-located and we assume linear plane-wave propagation in a rigid-walled duct below the first transverse-mode cut-off.

The duct has uniform cross-sectional area $S$ and contains a lossless, nondispersive fluid of density $\rho_0$ and sound speed $c_0$. We use the harmonic time convention $e^{-\mathrm{i}\omega t}$. With the point element at $x=0$ and incidence from the left, the pressure field is
\begin{equation}
    p(x,t)=
    \begin{cases}
        p_{\mathrm{in}}(t-x/c_0)+p_r(t+x/c_0), & x<0,\\
        p_t(t-x/c_0), & x>0,
    \end{cases}
    \label{eq:travelling_wave_fields}
\end{equation}
where $p_{\mathrm{in}}$, $p_r$ and $p_t$ denote the incident, reflected and transmitted waveforms at $x=0$.

At the point element, pressure continuity and the injected volume velocity $Q(t)$ impose
\begin{equation}
    \begin{aligned}
        &p(0^+,t)=p(0^-,t),\\
        &U(0^+,t)-U(0^-,t)=Q(t),
    \end{aligned}
    \label{eq:element_boundary_conditions}
\end{equation}
where $U=Su$ is the axial volume velocity and $u$ is the axial particle velocity, taken as positive in the $+x$ direction. Using the travelling-wave relations $U^\pm=\pm Sp^\pm/(\rho_0c_0)$ gives
\begin{equation}
    \begin{aligned}
        p_t(t)&=p_{\mathrm{in}}(t)+p_r(t),\\
        Q(t)&=Y_0p_r(t),
    \end{aligned}
    \label{eq:point_scattering_relations}
\end{equation}
where $Y_0=2S/(\rho_0c_0)$ is the sum of the characteristic volume-velocity admittances of the identical duct sections on either side.

The total local pressure, $p(0,t)=p_{\mathrm{in}}(t)+p_r(t)=p_t(t)$, includes the oscillator's own generated field. This pressure drives the internal oscillator coordinate $X(t)$ through a fixed delay $\tau$:
\begin{equation}
    \ddot X(t)+\gamma(t)\dot X(t)+\omega_0^2(t)X(t)
    =\alpha p(0,t-\tau),
    \label{eq:oscillator_time}
\end{equation}
where $\gamma(t)$ and $\omega_0(t)$ are the prescribed damping
coefficient and resonance frequency, respectively, $\alpha$ is a constant
pressure coupling coefficient, and $\tau\geq0$ is a fixed
controller delay. The injected volume velocity is
\begin{equation}
    Q(t)=\beta\dot X(t),
    \label{eq:Q_beta_Xdot}
\end{equation}
with constant coupling coefficient $\beta$. 
For constant $\gamma$ and $\omega_0$, the acoustic admittance $Y(\omega)\equiv Q(\omega)/p(0,\omega)$ follows from Eqs.~\eqref{eq:oscillator_time} and \eqref{eq:Q_beta_Xdot}:
\begin{equation}
    Y(\omega)=
    \frac{-\ii\omega\alpha\beta\ee^{\ii\omega\tau}}
         {\omega_0^2-\omega^2-\ii\gamma\omega}.
    \label{eq:oscillator_admittance}
\end{equation}
The denominator has the standard driven damped-oscillator form. When resonance frequency or damping varies in time, different frequency components become coupled and a scalar admittance at each frequency no longer describes the response. We therefore use \eqref{eq:oscillator_time} directly to determine the controls required for a prescribed acoustic response.

\subsection{Inverse design of the oscillator parameters}
\label{sec:inverse_oscillator_design}

\noindent For a specified incident waveform $p_{\mathrm{in}}(t)$, we seek the oscillator controls that produce a desired transmitted waveform $p_t^\star(t)$. Combining \eqref{eq:point_scattering_relations} with \eqref{eq:Q_beta_Xdot} gives the required oscillator velocity,
\begin{equation}
    \dot X^\star(t)
    =C\big[p_t^\star(t)-p_{\mathrm{in}}(t)\big],
    \quad
    C\equiv\frac{Y_0}{\beta}.
    \label{eq:Xdot_Cpr}
\end{equation}
Taking $X^\star(0)=0$, we define
\begin{equation}
    F(t)\equiv
    \int_0^t
    \big[p_t^\star(t')-p_{\mathrm{in}}(t')\big]
    \,\mathrm{d}t',
    \label{eq:F_def}
\end{equation}
so that $X^\star=CF$, $\dot X^\star=C\dot F$
and $\ddot X^\star=C\ddot F$.
The target must also be compatible with the initial
oscillator velocity,
$\dot X^\star(0)=C[p_t^\star(0)-p_{\mathrm{in}}(0)]$.

The target transmitted field therefore determines the
required oscillator displacement, velocity and acceleration.
For the ideal point element, pressure continuity also gives
$p^\star(0,t)=p_t^\star(t)$.
Substituting the target motion and driving pressure into
\eqref{eq:oscillator_time} gives the inverse constraint
\begin{equation}
    \gamma(t)\dot F(t)+\omega_0^2(t)F(t)=b(t),
    \label{eq:inverse_control_constraint}
\end{equation}
where
\begin{equation}
    b(t)=\frac{\alpha}{C}p_t^\star(t-\tau)-\ddot F(t).
    \label{eq:inverse_control_rhs}
\end{equation}
The inverse formulation allows the target transmitted waveform to be specified a priori, rather than obtained as the response to a chosen modulation. Together with the incident field, this target determines $F(t)$ and $b(t)$, leaving the time-dependent resonance frequency and damping to satisfy one scalar constraint at each time.
The solution is generally nonunique, providing freedom to impose additional requirements, such as proximity to reference values or
bounds on the controls and their rates of variation. These requirements constrain which target waveforms can be realised. 

Satisfying the inverse constraint does not by itself
guarantee bounded controls or stable operation.
In particular, the constraint can become ill conditioned
when both $F$ and $\dot F$ are small but the required forcing
$b(t)$ remains appreciable. If both vanish while $b(t)\ne0$, no finite control values can satisfy the prescribed target.
We next apply this construction to pulse scattering,
extending the acoustic coupling to account for spatially
separated sensing and actuation.

%% file: numerical.tex
\section{Inverse-designed pulse scattering}
\label{sec:inverse_pulse_scattering}

\begin{figure*}[!t]
    \centering
    \includegraphics[width=0.9\textwidth]{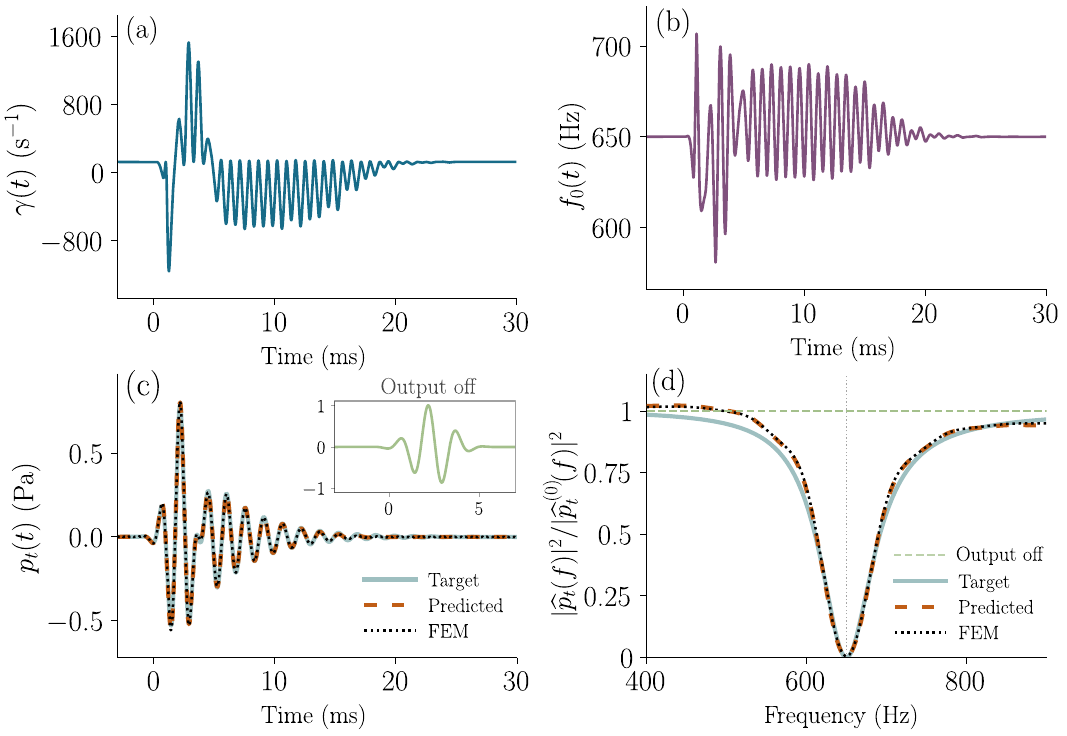}
    \caption{
        \textbf{Inverse-designed spectral shaping of a transmitted pulse:}
        \textit{a)} Designed damping $\gamma(t)$.
        \textit{b)} Designed resonance frequency $f_0(t)=\omega_0(t)/(2\pi)$.
        \textit{c)} Target transmitted pressure, forward-model prediction and finite-element result (FEM). The inset shows the transmitted reference pulse with the controlled source $S_\mathrm{c}$ disabled (``Output off''), using the same units and time origin as the main panel.
        \textit{d)} Corresponding spectral power normalised by each model's output-off reference, $|\widehat p_t(f)|^2/|\widehat p_t^{(0)}(f)|^2$. The green dashed line marks the reference level of unity.
        The incident pulse has a $650~\mathrm{Hz}$ carrier, a Gaussian amplitude envelope with $\sigma=1~\mathrm{ms}$ and a peak amplitude of $1~\mathrm{Pa}$.
        The target waveform is constructed by applying a notch filter centred at $650~\mathrm{Hz}$ with quality factor $8$ to the output-off transmitted pulse, prescribing zero spectral amplitude at the notch centre.
        Source $S_\mathrm{c}$ and control microphone $M_\mathrm{c}$ are separated by $18~\mathrm{mm}$. The controller delay is $\tau=0.70~\mathrm{ms}$.
        Numerical methods and the plotted time origin are described
        in Appendix~\ref{app:numerical_methods}.
    }
    \label{fig:inverse_pulse_notch}
\end{figure*}

\noindent We now apply the inverse constraint in \eqref{eq:inverse_control_constraint} to give an otherwise
uniform waveguide a resonator-like transmission response, without introducing a physical resonant cavity. A spectral notch provides a familiar frequency-selective target against which to test the construction. A suitable time-independent convolution filter could also produce the prescribed target waveform \cite{cho2020digitally}.
Here, the purpose is to demonstrate how that target can be realised through time-dependent resonance and damping, while accounting for the acoustic feedback driving the oscillator.

\begin{figure}[t]
    \centering
    \includegraphics[width=\columnwidth]{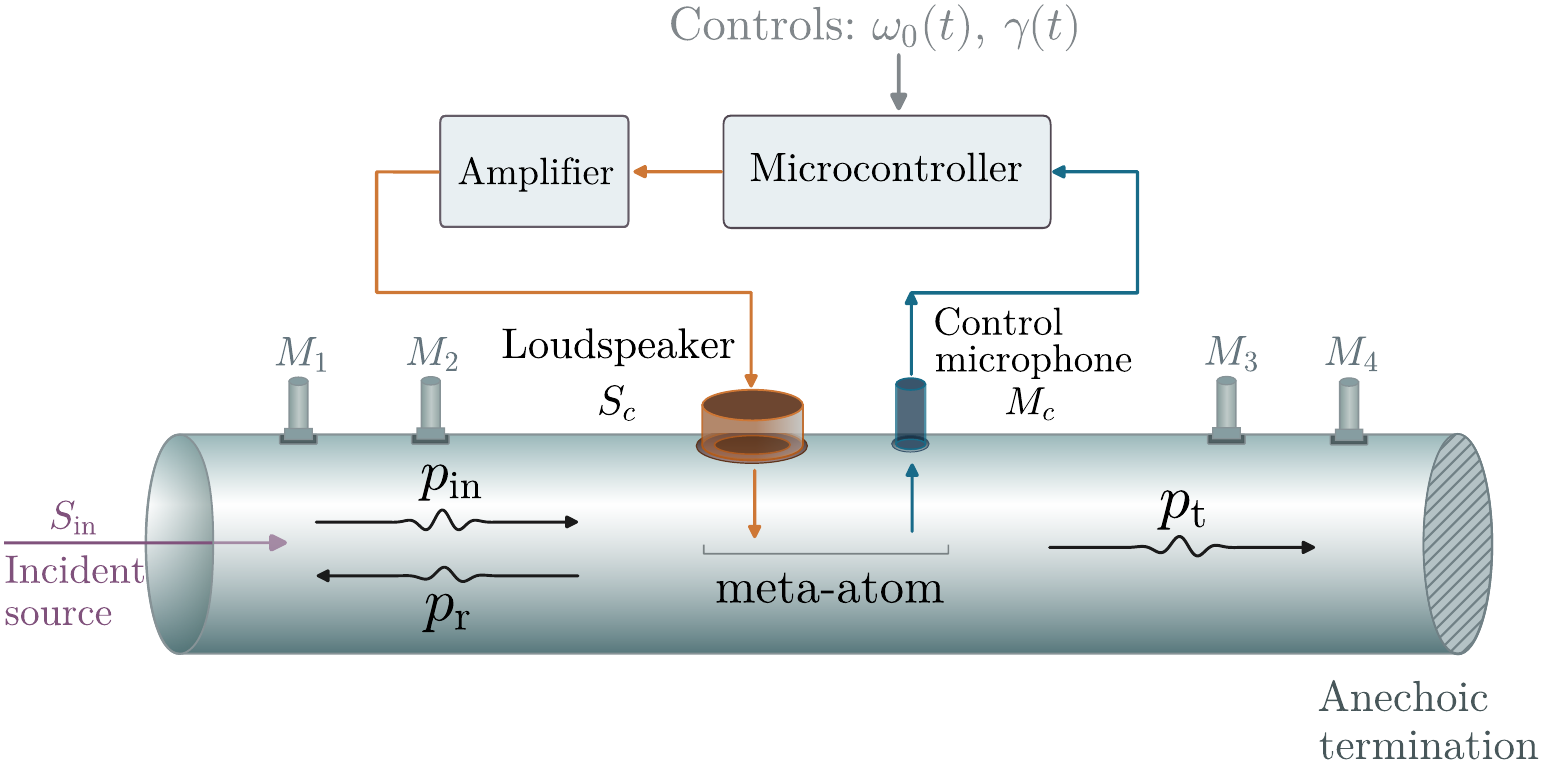}
    \caption{\textbf{Experimental implementation:}
        An upstream source $S_{\mathrm{in}}$ supplies the
        incident excitation. The control microphone $M_\mathrm{c}$, positioned $d=18~\mathrm{mm}$ downstream of the meta-atom loudspeaker $S_\mathrm{c}$, supplies the pressure input to a microcontroller implementing the oscillator dynamics with prescribed parameters $\omega_0(t)$ and $\gamma(t)$. The controller drives $S_\mathrm{c}$ through an amplifier. Teal and orange arrows indicate the sensing and actuation paths,
        respectively. Microphones $M_1$--$M_4$ characterise the acoustic fields on either side of the meta-atom. Black arrows indicate wave propagation directions. The duct has an anechoic downstream termination.}
    \label{fig:setup}
\end{figure}

The numerical model uses the source--sensor arrangement shown in Fig.~\ref{fig:setup}; the amplifier and microcontroller depict the experimental implementation discussed in Sec.~\ref{sec:experiment}. An upstream source $S_{\mathrm{in}}$ supplies the incident pulse. The meta-atom loudspeaker $S_\mathrm{c}$ is represented by a localised monopole flow source. The control microphone $M_\mathrm{c}$, positioned a distance $d$ downstream, supplies the pressure driving the internal oscillator, whose velocity determines the injected flow. Because $M_\mathrm{c}$ senses both the incident and generated fields, this arrangement retains acoustic feedback. Microphone pairs $M_1$--$M_2$ and $M_3$--$M_4$ characterise the upstream and downstream fields, respectively. Sound propagation from $S_\mathrm{c}$ to $M_\mathrm{c}$ introduces a finite travel time $\tau_{\mathrm{prop}}$, in addition to the controller delay $\tau$ applied to the sensed pressure. Both affect the feedback phase. 

The target transmitted waveform $p_t^\star(t)$ is constructed by applying a notch filter to $p_t^{(0)}(t)$, the transmitted
reference pulse with source $S_\mathrm{c}$ disabled. This specifies both the amplitude and phase of the target spectrum. $S_\mathrm{c}$ must therefore generate the additional field $p_{t,S_\mathrm{c}}^\star(t)=p_t^\star(t)-p_t^{(0)}(t)$.

Propagation from $S_\mathrm{c}$ to the downstream position where the transmitted field is evaluated is described by
\begin{equation}
    \widehat p_{t,S_\mathrm{c}}(\omega)
    =H_t(\omega)\widehat Q(\omega),
    \label{eq:source_transmission_transfer}
\end{equation}
where $H_t(\omega)$ is the transmitted pressure per unit injected volume velocity and hats denote temporal Fourier transforms. 
The transfer function $H_t(\omega)$ is obtained from a separate finite-element calculation in which $S_\mathrm{c}$ is driven with a prescribed waveform while $S_{\mathrm{in}}$ is disabled, as described in Appendix~\ref{app:numerical_methods}. 
Inverting this relation determines $Q^\star(t)$ and hence the target oscillator motion through $Q^\star=\beta\dot X^\star$.

From \eqref{eq:point_scattering_relations}, the pressure emitted by the
ideal point source $S_\mathrm{c}$ is $Q/Y_0$. Within the lossless plane-wave approximation, this field reaches $M_\mathrm{c}$ after
travel time $\tau_{\mathrm{prop}}$, without a change in amplitude. The total target pressure at $M_\mathrm{c}$ is therefore
\begin{equation}
    p_{M_\mathrm{c}}^\star(t)
    =p_{\mathrm{drive}}(t)
    +\frac{Q^\star(t-\tau_{\mathrm{prop}})}{Y_0},
    \label{eq:target_detector_pressure}
\end{equation}
where $p_{\mathrm{drive}}(t)$ is the pressure at $M_\mathrm{c}$ with source $S_\mathrm{c}$ disabled, and
$\tau_{\mathrm{prop}}$ is the travel time from $S_\mathrm{c}$ to $M_\mathrm{c}$.

Substituting the target motion and pressure at $M_\mathrm{c}$ into \eqref{eq:oscillator_time} gives
\begin{equation}
\begin{aligned}
    \gamma(t)\dot X^\star(t)
    +\omega_0^2(t)X^\star(t)
    =\alpha p_{M_\mathrm{c}}^\star(t-\tau)
       -\ddot X^\star(t).
\end{aligned}
    \label{eq:pulse_inverse_constraint}
\end{equation}
This is the counterpart of \eqref{eq:inverse_control_constraint} for spatially separated sensing and actuation. In the co-located model, the target motion follows directly from $X^\star=CF$, but here it is instead determined from the required source flow using $Q^\star=\beta\dot X^\star$, while the driving pressure includes propagation from $S_\mathrm{c}$ to $M_\mathrm{c}$.

Using \eqref{eq:pulse_inverse_constraint}, we select the time-dependent resonance frequency and damping to remain close to the reference values $f_{0,\mathrm{ref}}=650~\mathrm{Hz}$ and
$\gamma_{\mathrm{ref}}=125.7~\mathrm{s}^{-1}$, with gradual
transitions back to these values outside the interaction. Details of the control selection and implementation of the controller delay are given in Appendix~\ref{app:numerical_methods}. We use the selected controls to predict the transmitted waveform by time-stepping the oscillator equations, accounting for propagation to $M_\mathrm{c}$ and the downstream microphones $M_3$--$M_4$. We apply the same controls in a finite-element calculation that solves the acoustic field and oscillator dynamics together.

Figure~\ref{fig:inverse_pulse_notch}(a,b) shows the designed damping and resonance frequency, which vary on timescales comparable to the carrier period. Together they control the amplitude and phase of the generated field, producing destructive interference with the background transmission around the target frequency. Intervals of negative damping require an active implementation capable of supplying energy to the oscillator. 

The resulting transmitted waveform closely follows the target
(Fig.~\ref{fig:inverse_pulse_notch}(c)), reproducing the designed spectral notch around $650\,\mathrm{Hz}$ (Fig.~\ref{fig:inverse_pulse_notch}(d)).
Away from the notch, the transmitted spectral power
approaches the output-off level. The agreement between the forward-model and finite-element results supports the separated source--sensor description used in the inverse construction.

The inverse-designed schedules can also serve as specifications for a tunable physical resonator: for fixed parameters and zero controller delay, the oscillator admittance in \eqref{eq:oscillator_admittance} has the same form as that of a subwavelength Helmholtz resonator. Translating these schedules into changes in resonator geometry and damping would require an implementation that can follow their rapid temporal variation, while mechanical tuning and actuator dynamics place practical restrictions on the accessible parameter changes \cite{paul2026bound, langfeldt2023controlling}. A microphone--loudspeaker pair instead allows the oscillator dynamics to be prescribed electronically. We next demonstrate this approach experimentally, using inverse design within the available control ranges.

%% file: experiment.tex
\section{Experimental implementation}
\label{sec:experiment}

We experimentally realised the spatially separated sensing
and actuation shown in Fig.~\ref{fig:setup}, using a loudspeaker
$S_\mathrm{c}$ and control microphone $M_\mathrm{c}$ mounted
in an impedance tube. A microcontroller implements the oscillator dynamics of \eqref{eq:oscillator_time}, with the driving pressure supplied by microphone $M_\mathrm{c}$. At each sampling step, it updates the internal oscillator
state using the prescribed parameters $\omega_0(t)$ and
$\gamma(t)$ and the measured pressure with an imposed
controller delay $\tau=0.70~\mathrm{ms}$,
matching the value used in the preceding numerical example.
This imposed delay is separate from acoustic propagation
between the loudspeaker and control microphone.
The oscillator velocity determines the electrical drive
signal, which passes through an amplifier to the loudspeaker.
Together these components, coupled by acoustic propagation in the duct and electronic feedback, implement the programmable
meta-atom.

\begin{figure*}[!t]
    \centering
    \includegraphics[width=\textwidth]{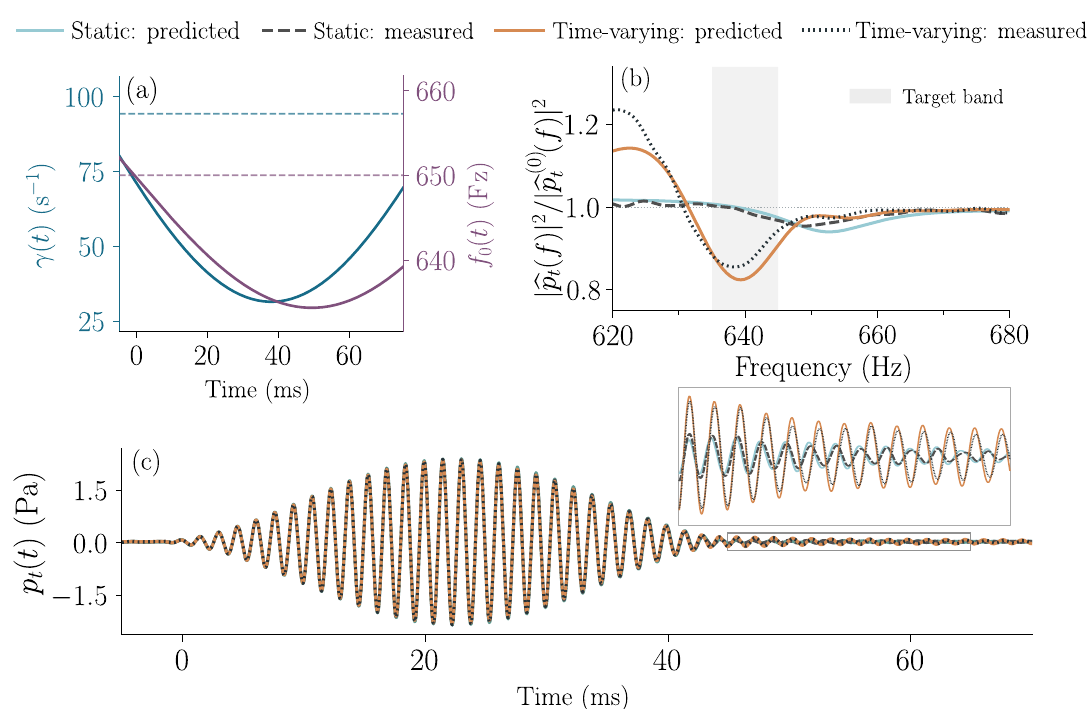}
    \caption{%
        \textbf{Experimental spectral shaping of a transmitted acoustic pulse:}
        \textit{a)} Inverse-designed damping $\gamma(t)$ and resonance frequency $f_0(t)$. Both vary sinusoidally at $5~\mathrm{Hz}$ about the static reference values $\gamma_{\mathrm{ref}}=94.2~\mathrm{s}^{-1}$ and $f_{0,\mathrm{ref}}=650~\mathrm{Hz}$, indicated by dashed horizontal lines. The modulation amplitudes are $\Delta\gamma=62.8~\mathrm{s}^{-1}$ and $\Delta f_0=15.654~\mathrm{Hz}$.
        \textit{b)} Transmitted spectral power normalised by the corresponding output-off spectrum. The shaded region marks the $635$--$645~\mathrm{Hz}$ target band, over which inverse design minimises integrated transmitted power.
        \textit{c)} Predicted and measured transmitted pressure for static and time-varying operation. The inset enlarges the boxed portion of the pulse tail, with time in milliseconds and pressure in pascals; colours and linestyles are shared with panel \textit{b)}.
        The incident excitation has a $650~\mathrm{Hz}$ carrier and a $50~\mathrm{ms}$ Hann amplitude envelope. Calibration, acquisition and processing details are given in Appendix~\ref{app:experimental_methods}.
    }
    \label{fig:experimental_pulse}
\end{figure*}

The loudspeaker $S_\mathrm{c}$ and microphone $M_\mathrm{c}$ are mounted flush with the inner tube wall, with $M_\mathrm{c}$ positioned $18~\mathrm{mm}$ downstream of $S_\mathrm{c}$. The measurements are performed well below
the cut-on frequency of the first transverse mode,
supporting a plane-wave description of propagation.
The upstream source $S_{\mathrm{in}}$ supplies the incident excitation, and an anechoic termination is fitted at the downstream end.
We reconstruct the incident, reflected and transmitted pressure waveforms from four measurement microphones $M_1$--$M_4$, arranged in pairs upstream and downstream of the meta-atom, using the plane-wave decomposition described in Appendix~\ref{app:four_microphone_method}.
We denote the transmitted reference pressure by $p_t^{(0)}(t)$, where the superscript $(0)$ indicates that the meta-atom remains physically installed but its controlled loudspeaker drive is disabled. Its transmitted pressure spectrum produces the output-off reference used for normalisation.

To design controls for this apparatus, we combined calibrated
sensing, actuation and acoustic propagation responses with the discrete oscillator equations implemented in the microcontroller. This model was used to select the controls and predict the transmitted response. Calibration and numerical implementation are described in Appendix~\ref{app:experimental_methods}.

We used a $650~\mathrm{Hz}$ sinusoidal pulse with a $50~\mathrm{ms}$ Hann amplitude envelope. This longer pulse concentrated the incident spectrum around the carrier,
allowing us to use slower parameter variations than in the numerical example.
Motivated by studies of periodically modulated acoustic resonators \cite{cidlinsky2025time,paul2026bound}, we restricted the resonance frequency and damping to sinusoidal temporal modulation at $5~\mathrm{Hz}$ about the static operating values $f_{0,\mathrm{ref}}=650~\mathrm{Hz}$ and $\gamma_{\mathrm{ref}}=94.2~\mathrm{s}^{-1}$ {(see Eqs.~\eqref{eq:app_pulse_resonance_schedule} and \eqref{eq:app_pulse_damping_schedule}). Although the modulation is slow relative to the carrier, the modulation-to-carrier frequency ratio is of the same order as that used in microwave waveform-shaping experiments \cite{hooper2025harnessing}.
The modulation amplitudes and phases were selected by optimisation using the calibrated forward model, with the coupling coefficient $\alpha$ held fixed. The modulation amplitudes were bounded to retain positive damping and remain within the experimental operating range; the optimisation also penalised large modulation amplitudes and excessive loudspeaker drive.

Within these constraints, we selected the controls to minimise
transmitted spectral power integrated over $635$--$645~\mathrm{Hz}$, normalised by the output-off power integrated over the same band. This target band is shaded
in Fig.~\ref{fig:experimental_pulse}(b); no particular notch shape was prescribed. The controls were fixed before measurement and synchronised with the incident pulse using an acoustic marker. Optimisation and synchronisation details are given in Appendix~\ref{app:experimental_methods}.

Figure~\ref{fig:experimental_pulse} compares predicted and measured responses for static and inverse-designed time-varying operation. The static prediction uses the same calibrated forward model, with the controller enabled and $f_0=650~\mathrm{Hz}$ and $\gamma=94.2~\mathrm{s}^{-1}$ held fixed (dashed lines in Fig.~\ref{fig:experimental_pulse}(a)). The static response exhibits a shallow transmission minimum near its programmed resonance frequency of $650~\mathrm{Hz}$ (Fig.~\ref{fig:experimental_pulse}(b)). The inverse-designed controls produce a larger reduction within the selected $635$--$645~\mathrm{Hz}$ band. The forward prediction captures the overall spectral shape.

Although the static and time-varying pressure traces appear nearly indistinguishable over the main pulse (Fig.~\ref{fig:experimental_pulse}(c)), the inset shows stronger residual oscillations under time-varying control, which are reproduced by the prediction. This longer tail is consistent with the lower programmed damping during the interaction: the oscillator parameters correspond to $Q\approx43$ in the static case and an instantaneous $Q\approx128$ near the damping minimum. The residual oscillations contribute to differences in the transmitted spectrum despite being small relative to the peak pulse pressure. The reduction in the target band is accompanied by increased transmission at some lower frequencies, showing spectral shaping rather than broadband attenuation.
These results demonstrate inverse-designed reduction of transmitted spectral power using bounded sinusoidal resonance and damping controls. A complementary continuous-wave experiment targets a reflected sideband amplitude, illustrating a different scattering objective within the same framework (Appendix~\ref{app:experimental_inverse_cw}).

%% file: conclusion.tex
\section{Summary and Conclusion}
\label{sec:conclusion}

\noindent We developed an inverse-design framework that determines time-dependent resonance and damping controls for a specified acoustic scattering objective, accounting for acoustic feedback and spatially separated sensing and actuation. A numerical pulse example reproduced a prescribed transmission notch characteristic of an acoustic resonator, with agreement between the oscillator model and finite-element calculations. The corresponding oscillator parameters could guide the design of a physical resonator for a similar response.
Experimentally, bounded sinusoidal controls reduced transmitted spectral power in a selected frequency band relative to a fixed-parameter reference. The accessible response was constrained by positive damping, bounded loudspeaker drive and slow sinusoidal modulation. 

At a modulation frequency of $5~\mathrm{Hz}$, the controls traverse a quarter of a modulation cycle during the $50~\mathrm{ms}$ experimental pulse. Higher modulation rates would allow the resonance frequency and damping to vary appreciably during shorter pulses. The numerical example shows how non-sinusoidal variations on the carrier timescale can reproduce a prescribed transmitted waveform. Implementing those particular controls would require extending the stable operating range of the apparatus to accommodate the rapid variations and intervals of negative damping. 

Inverse design could be used to select controls for digitally programmable acoustic meta-atoms \cite{cho2020digitally} in a duct. A desired attenuation band could serve as the design objective for wall-mounted sensors and actuators, allowing the duct's transmission response to be retuned in software while preserving the resonator geometry and keeping the passage open to airflow. The demonstrated controls were designed for specified incident excitations. Extending the optimisation to account for variations in incident waveforms and arrival times, as well as uncertainty in the calibrated response, could improve robustness in practical use.

Arrays of programmable resonators offer a further extension, with controls varying in space as well as time. Inverse design could then determine local oscillator schedules for collective objectives such as prescribed dispersion or frequency conversion, connecting the element dynamics with effective descriptions of time-varying acoustic media \cite{zhu2023effective}. This would require accounting for acoustic coupling between elements and establishing the conditions under which an effective-medium description applies. Programmed nonlocal couplings between resonators would provide additional freedom to tailor both dispersion and attenuation \cite{edge2025engineering}. Network models that emulate moving-media effects through direction-dependent propagation paths suggest another direction for programmable acoustic arrays \cite{lawrie2026doppler}.

This work establishes a route from acoustic design objectives to programmable resonator dynamics by using the desired scattering response as the seed point for selecting temporal controls.

%% file: app_num.tex
\appendix

\section{Finite-element modelling}
\label{app:numerical_methods}

This appendix describes the finite-element calculation
used to test the inverse-designed pulse response shown
in Fig.~\ref{fig:inverse_pulse_notch}.
Simulations are performed in COMSOL Multiphysics 6.3
using the two-dimensional Pressure Acoustics, Transient
interface.
The model comprises a uniform waveguide with sound-hard
walls and spatially separated flow-source and pressure-sensing
positions, labelled $S_\mathrm{c}$ and $M_\mathrm{c}$ in
Fig.~\ref{fig:setup}, on the same wall.
The acoustic field and oscillator dynamics are solved
together using the prescribed control schedules.
The simulation parameters are summarised
in Table~\ref{tab:fem_params}.
A pulse is imposed at the upstream
boundary, with carrier frequency $650~\mathrm{Hz}$
and a Gaussian amplitude envelope of width
$\sigma=1~\mathrm{ms}$, centred at $20~\mathrm{ms}$.
The peak incident-pressure envelope is $1~\mathrm{Pa}$.
Plane-wave radiation conditions allow outgoing waves
to leave the waveguide with minimal reflections.

The oscillator dynamics of
Eq.~\eqref{eq:oscillator_time} are implemented using
point ordinary differential equations at microphone $M_\mathrm{c}$.
The driving pressure is the total acoustic pressure
at $M_\mathrm{c}$, including the contribution generated
by source $S_\mathrm{c}$.
The oscillator velocity drives a point flow source at $S_\mathrm{c}$.
Solving the field and oscillator together therefore
retains propagation between the source and sensor
and the resulting feedback.
The acoustic field, oscillator and auxiliary delay
states are initially zero.

In the two-dimensional formulation, the source strength
is a volume flow rate per unit out-of-plane length.
To connect this with the volume-flow description
used in the theory, it is multiplied by an effective
depth $d_{\mathrm{eff}}=S/D$, where $S$ and $D$ are
the cross-sectional area and diameter of the
corresponding circular tube.
This expresses the source strength as an equivalent
volume flow.
The COMSOL coefficients $\alpha_{\mathrm c}$ and
$\beta_{\mathrm c}$ specify the pressure coupling
and two-dimensional flow-source strength, respectively.
The latter is converted to the volume-flow coupling
used in the forward model through the effective depth.

The acoustic transfer paths used in the forward model
are obtained from separate finite-element reference calculations. With the source $S_\mathrm{c}$ disabled and excitation $S_\mathrm{in}$ applied, the pressure
recorded at $M_\mathrm{c}$ supplies the background drive
$p_{\mathrm{drive}}(t)$, while the transmitted pressure
provides $p_t^{(0)}(t)$.

Additional reference calculations, with the upstream excitation disabled and a prescribed flow applied at $S_\mathrm{c}$, determine the pressure generated per unit equivalent volume flow.
The transmission response supplies the transfer function $H_t$ used in
Eq.~\eqref{eq:source_transmission_transfer}.
Propagation from $S_\mathrm{c}$ to $M_\mathrm{c}$ is represented
by the travel-time delay $\tau_{\mathrm{prop}}$, with
unchanged amplitude under the lossless plane-wave
approximation used in \eqref{eq:target_detector_pressure}.
The resulting source-generated pressure at $M_\mathrm{c}$ is added to the
background drive throughout the forward calculation.

The time-dependent controls are calculated from Eq.~\eqref{eq:pulse_inverse_constraint} by selecting the damping and squared resonance frequency that minimise their scaled departure from the reference values $\gamma_{\mathrm{ref}}=125.7~\mathrm{s}^{-1}$ and $\omega_{\mathrm{ref}}^2=(2\pi\times650~\mathrm{s}^{-1})^2$. The quantity minimised at each time is
\begin{equation}
    \left(\frac{\gamma-\gamma_{\mathrm{ref}}}{\omega_{\mathrm{ref}}}\right)^2
    +\left(\frac{\omega_0^2-\omega_{\mathrm{ref}}^2}{\omega_{\mathrm{ref}}^2}\right)^2.
\end{equation}
A smooth temporal gate returns the controls to their reference values outside the pulse interaction.

The inverse-designed damping $\gamma(t)$ and squared
resonance frequency $\omega_0^2(t)$ are imported into
COMSOL as functions of time.
Linear interpolation is used between samples.
The same control schedules are used in the
forward-model and finite-element calculations.
The imposed controller delay $\tau=0.70~\mathrm{ms}$ is represented by the third-order Pad\'e approximation \cite{matlabpade},
\begin{equation}
    e^{-s\tau}\approx
    \frac{120-60s\tau+12(s\tau)^2-(s\tau)^3}
         {120+60s\tau+12(s\tau)^2+(s\tau)^3},
    \label{eq:app_pade_transfer}
\end{equation}
where $s$ is the Laplace variable. This approximation is implemented using three auxiliary first-order differential equations with zero initial conditions and is used in both the forward-model and finite-element calculations.
The simulation covers $0$--$100~\mathrm{ms}$ using
adaptive time stepping with a maximum step of
$11.1~\upmu\mathrm{s}$.
Cross-section-averaged pressures are recorded at positions $M_1$--$M_4$, arranged in pairs upstream and downstream of the source.
Wave decomposition separates the reflected and
transmitted components, whose spectra are obtained
by Fourier transformation.

The transmitted spectral power is normalised by the
corresponding control-off spectrum, obtained
with $S_\mathrm{c}$ disabled while retaining the upstream
excitation.
For Fig.~\ref{fig:inverse_pulse_notch}, all time-domain
curves and control schedules are shifted by the same
offset, defined by the rising edge of the control-off
incident-pressure envelope reaching $5\%$ of its peak.
This changes only the displayed time origin.

\begin{table}[t]
    \centering
    \caption{Parameters of the finite-element model.}
    \label{tab:fem_params}
    \renewcommand{\arraystretch}{1.1}
    \begin{tabular}{@{}ll@{}}
        \toprule
        Parameter & Value \\
        \midrule
        Waveguide length & $400~\mathrm{mm}$ \\
        Waveguide height & $44~\mathrm{mm}$ \\
        Source--sensor separation, $S_\mathrm{c}$--$M_\mathrm{c}$ & $18~\mathrm{mm}$\\
        Air density, $\rho_0$ & $1.21~\mathrm{kg\,m^{-3}}$ \\
        Sound speed, $c_0$ & $343~\mathrm{m\,s^{-1}}$ \\
        \addlinespace
        Oscillator input coupling, $\alpha_{\mathrm c}$ & $30~\mathrm{Pa^{-1}\,s^{-2}}$ \\
        Flow-source coefficient, $\beta_{\mathrm c}$ & $7\times10^{-3}~\mathrm{m^2}$ \\
        Controller delay, $\tau$ & $0.70~\mathrm{ms}$ \\
        \addlinespace
        Incident carrier frequency & $650~\mathrm{Hz}$ \\
        Peak pressure envelope & $1~\mathrm{Pa}$ \\
        Gaussian envelope width, $\sigma$ & $1~\mathrm{ms}$ \\
        Pulse-centre time & $20~\mathrm{ms}$ \\
        \addlinespace
        Maximum solver timestep & $11.1~\upmu\mathrm{s}$ \\
        Exported time spacing & $50~\upmu\mathrm{s}$ \\
        Simulation duration & $100~\mathrm{ms}$ \\
        \bottomrule
    \end{tabular}
\end{table}

%% file: app_exp.tex
\section{Experimental methods}
\label{app:experimental_methods}

\noindent This appendix describes the apparatus, controller, calibration and processing used for the experimental results.

\subsection{Apparatus and geometry}
\label{app:experimental_apparatus}

\noindent The apparatus is shown in Fig.~\ref{fig:setup}.
Measurements are performed in a Mecanum impedance and transmission tube of nominal internal diameter $44.4~\mathrm{mm}$, with a manufacturer-specified operating range of $45$--$4300~\mathrm{Hz}$.\footnote{Mecanum, Impedance tube,
\url{https://mecanum.com/measuring-instruments/conventional-tubes/},
accessed 4 November 2026.}
The measurements around $650~\mathrm{Hz}$ are well below the first transverse-mode cut-on frequency, supporting a plane-wave description in the uniform tube sections.

The incident excitation is generated by the tube's source speaker $S_{\mathrm{in}}$, driven through its amplifier by a National Instruments data-acquisition system. An anechoic termination is fitted downstream. The meta-atom loudspeaker $S_\mathrm{c}$ and microphone $M_\mathrm{c}$ are mounted approximately flush with the waveguide wall in a custom lid, with an axial separation of $18~\mathrm{mm}$. Their axial centres define the actuation and sensing reference planes, respectively. A microcontroller processes the signal from $M_\mathrm{c}$ and drives $S_\mathrm{c}$ through an amplifier.

Four measurement microphones, $M_1$--$M_4$, are arranged
in pairs upstream and downstream of the meta-atom.
Their signals are recorded by the National Instruments
system independently of the control microphone.

\subsection{Digital controller implementation}
\label{app:digital_controller}

\noindent An Adafruit ItsyBitsy M4 microcontroller implements
the oscillator dynamics at $20~\mathrm{kHz}$,
with sampling interval $T_s=50~\upmu\mathrm{s}$.
The control-microphone signal is sampled by the
analogue-to-digital converter (ADC), and its mean
bias is subtracted to give the input $m_n$.

The oscillator follows
\begin{equation}
    \ddot X+\gamma(t)\dot X+\omega_0^2(t)X
    =\alpha_{\mathrm{fw}}m(t-\tau),
    \label{eq:app_controller_dynamics}
\end{equation}
where $\alpha_{\mathrm{fw}}$ couples the ADC input
to the oscillator.
Its relation to the pressure coupling in the main
text includes the calibrated microphone response.
The imposed delay $\tau=0.70~\mathrm{ms}$ is
implemented using a buffer of 14 microphone samples,
separately from acoustic propagation.

At each sample, the acceleration and updated
oscillator state are calculated as
\begin{align}
    &a_n=\alpha_{\mathrm{fw}}m_{n-14}
        -\gamma_n v_n-\omega_{0,n}^2X_n,
    \label{eq:app_acceleration_update}\\
    &v_{n+1}=v_n+T_sa_n,
    \label{eq:app_velocity_update}\\
    &X_{n+1}=X_n+T_sv_{n+1}.
    \label{eq:app_displacement_update}
\end{align}
Here, $X_n$ and $v_n$ are the oscillator displacement
and velocity.
The coefficients are evaluated at the current sample;
only the microphone input is delayed.
The oscillator state and delay buffer are initially zero.

The zero-centred digital-to-analogue converter (DAC)
command is proportional to the updated velocity,
\begin{equation}
    d_n=Gv_{n+1},
    \label{eq:app_dac_command}
\end{equation}
where $G$ is the output gain.
This provides the velocity-dependent actuation
represented by $Q=\beta\dot X$ in the ideal model,
with the physical loudspeaker response included
through calibration.

\begin{figure}[t]
    \centering
    \includegraphics[width=\columnwidth]
        {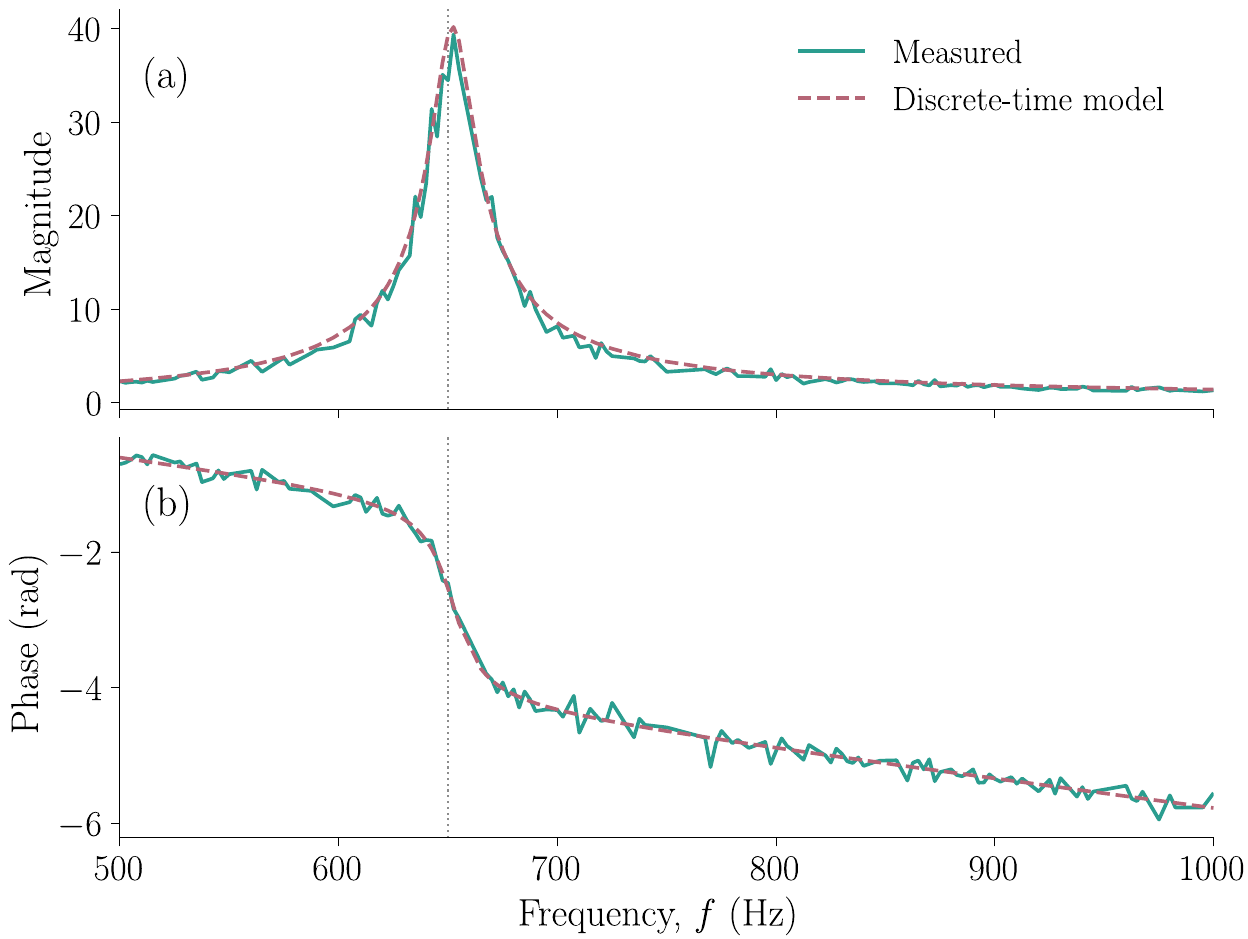}
    \caption{%
        Digital-controller validation:
        (a) magnitude and (b) unwrapped phase of
        the ADC-to-DAC transfer function
        $C_{\mathrm{fw}}(f)$.
        Solid curves show the measured response;
        dashed curves show the discrete-time prediction.
        The fixed settings are
        $f_0=650~\mathrm{Hz}$,
        $\gamma=125.7~\mathrm{s}^{-1}$,
        $\alpha_{\mathrm{fw}}/(2\pi)=20~\mathrm{Hz}$,
        $G=40$ and $\tau=0.70~\mathrm{ms}$.
        The dotted line marks the programmed
        resonance frequency.
    }
    \label{fig:app_digital_controller_validation}
\end{figure}

For fixed parameters, the digital-controller
transfer function is
\begin{equation}
    C_{\mathrm{fw}}(f)
    =\frac{\widehat d_{\mathrm{DAC}}(f)}
           {\widehat m_{\mathrm{ADC}}(f)},
    \label{eq:app_firmware_transfer}
\end{equation}
where the numerator and denominator are the Fourier
transforms of the zero-centred output and input.
Figure~\ref{fig:app_digital_controller_validation}
compares the measured response with that calculated
from the discrete updates, independently of the
physical sensing and actuation responses.

\subsection{Calibration and acoustic field reconstruction}
\label{app:experimental_calibration}

The calibration determines the passive acoustic
response and the sensing and actuation responses
surrounding the digital controller.
These measured transfer functions are incorporated
into the forward model.

\subsubsection{Measurement-microphone calibration}

The four measurement-microphone signals are recorded
simultaneously, with acquisition synchronised to
the incident excitation.
Voltages are converted to pressure using the individual
microphone sensitivities.

Relative amplitude and phase differences between
channels are corrected by microphone swapping.
With the controller output disabled, a multisine
excitation spanning $450$--$1050~\mathrm{Hz}$ is
recorded in the original arrangement.
Microphone $M_1$ is then exchanged with each of
the other microphones in turn, with each microphone
retaining its cable and acquisition channel.
Comparing the original and swapped measurements
separates the microphone-channel response from
the acoustic pressure differences between positions.
The resulting corrections, relative to $M_1$,
are applied to the session's microphone spectra
before wave decomposition.

\subsubsection{Wave decomposition and reference planes}
\label{app:four_microphone_method}

In each uniform tube section, the pressure is written
as a sum of forward- and backward-travelling waves.
Using the convention $e^{-\mathrm{i}\omega t}$,
\begin{equation}
    \widehat p(x,f)
    =\widehat p^{+}(f)e^{\mathrm{i}k(f)x}
     +\widehat p^{-}(f)e^{-\mathrm{i}k(f)x}.
    \label{eq:app_wave_decomposition}
\end{equation}
The two wave amplitudes are obtained from the calibrated
pressures at the two microphone positions in each pair,
separated by $30~\mathrm{mm}$.
The upstream pair $M_1$--$M_2$ determines the incident and reflected
waves; the downstream pair $M_3$--$M_4$ determines the transmitted
wave and any wave returning from the termination.
The four-microphone arrangement follows ASTM E2611. For the pulse measurements, the wave components are separated in the frequency domain, and the resulting spectra are inverse Fourier transformed to reconstruct the time-domain waveforms.

Propagation and area-change corrections account for
the intermediate mounting section and refer the fields
to planes immediately upstream and downstream of loudspeaker $S_\mathrm{c}$.
A complex wavenumber includes propagation loss
and its associated phase correction.

At these reference planes, the travelling pressure
components are related to the total pressure and
axial particle velocity by
\begin{equation}
    \widehat p^{\pm}
    =\frac{1}{2}
      \left(\widehat p\pm Z_0\widehat u\right),
    \label{eq:app_reference_plane_waves}
\end{equation}
where $Z_0=\rho_0c_0$.
The same reference planes and propagation corrections
are used throughout the calibration and analysis.

\subsubsection{Passive acoustic response}

The passive apparatus is characterised using measurements
with rigid and anechoic downstream terminations.
The meta-atom remains installed with its output disabled,
so the calibration includes the mounting section
and inactive components.

The two termination conditions provide independent
pressure and velocity measurements from which
the passive transfer matrix is determined:
\begin{equation}
    \begin{bmatrix}
        \widehat p_R^{(0)}(f)\\
        \widehat u_R^{(0)}(f)
    \end{bmatrix}
    =
    \mathbf T_0(f)
    \begin{bmatrix}
        \widehat p_L^{(0)}(f)\\
        \widehat u_L^{(0)}(f)
    \end{bmatrix},
    \label{eq:app_passive_transfer}
\end{equation}
where $L$ and $R$ denote the reference planes immediately
upstream and downstream of the control loudspeaker.

Subsequent measurements use the anechoic termination.
An output-off reference from each calibration session
is used to adjust the passive matrix so that it
reproduces that session's baseline pressure and velocity.
This adjusted matrix is denoted
$\widetilde{\mathbf T}_0(f)$.

\subsubsection{Microphone and loudspeaker responses}

Broadband chirps are recorded at several fixed
oscillator settings.
The microphone spectra are normalised by the electrical
excitation spectrum, and wave decomposition gives
the pressure and velocity on both sides of the
control loudspeaker.

The field generated by $S_\mathrm{c}$
is identified by subtracting the passive prediction
from the measured downstream field:
\begin{equation}
    \begin{bmatrix}
        \Delta\widehat p_R\\
        \Delta\widehat u_R
    \end{bmatrix}
    =
    \begin{bmatrix}
        \widehat p_R^{(\mathrm{on})}\\
        \widehat u_R^{(\mathrm{on})}
    \end{bmatrix}
    -
    \widetilde{\mathbf T}_0
    \begin{bmatrix}
        \widehat p_L^{(\mathrm{on})}\\
        \widehat u_L^{(\mathrm{on})}
    \end{bmatrix}.
    \label{eq:app_active_residual}
\end{equation}
All quantities depend on frequency.
Using the upstream field measured with the controller
enabled accounts for changes in that field caused
by loudspeaker $S_\mathrm{c}$.

The downstream-travelling part of the generated field is
\begin{equation}
    \widehat p_{\mathrm{act}}^{+}
    =\frac{1}{2}
      \left(\Delta\widehat p_R
            +Z_0\Delta\widehat u_R\right).
    \label{eq:app_generated_wave}
\end{equation}
The pressure at $M_\mathrm{c}$ is reconstructed by propagating
the downstream field from the reference plane at $S_\mathrm{c}$ through the $18~\mathrm{mm}$
source--sensor separation.

Comparing the reconstructed acoustic fields with
the recorded ADC and DAC signals determines the
sensing and actuation transfer functions:
\begin{align}
    \widehat m_{\mathrm{ADC}}
    &=H_{\mathrm{mic}}\widehat p_{M_\mathrm{c}},
    \label{eq:app_mic_conversion}\\
    \begin{bmatrix}
        \Delta\widehat p_R\\
        \Delta\widehat u_R
    \end{bmatrix}
    &=\mathbf H_{\mathrm{spk}}\widehat d_{\mathrm{DAC}}.
    \label{eq:app_speaker_conversion}
\end{align}
Thus, $H_{\mathrm{mic}}$ converts pressure at $M_\mathrm{c}$
to controller input, while $\mathbf H_{\mathrm{spk}}$
converts controller output to the acoustic field generated by $S_\mathrm{c}$.
A common pair of responses is fitted across the
fixed-controller measurements, with frequency smoothing
to reduce measurement fluctuations.

For fixed controls, their product
$\mathbf K=\mathbf H_{\mathrm{spk}}H_{\mathrm{mic}}$
combines with $C_{\mathrm{fw}}$ to predict the
generated field.
For time-varying controls, the two responses are
applied separately because sensing occurs at the
input frequencies and actuation at the frequencies
generated by the controller.

\subsection{Calibrated time-domain forward model}
\label{app:experimental_forward_model}

The forward model combines the calibrated transfer
functions with the digital oscillator. It is driven by the incident waveform reconstructed from an output-off reference measurement and predicts the reflected and transmitted pressures at the
reference planes used for the measurements.

The calibrated transfer functions are implemented
as causal finite-impulse-response (FIR) filters.
These describe how preceding inputs contribute
to the current response.
The filter coefficients are fitted to the real
and imaginary parts of the measured transfer functions
over $500$--$1000~\mathrm{Hz}$ at a sampling rate
of $20~\mathrm{kHz}$.
The filter duration is $30~\mathrm{ms}$, or
$40~\mathrm{ms}$ for paths including upstream-source
reflections.
The feedback filter uses only preceding loudspeaker
commands, since the microphone is sampled before
the current command is applied.

Reflections from the upstream excitation source $S_{\mathrm{in}}$
are also included. Although its electrical drive remains unchanged, enabling
the meta-atom speaker $S_\mathrm{c}$ changes the wave travelling towards
$S_{\mathrm{in}}$ and hence the field reflected back towards the meta-atom.
These changes across the fixed-controller calibration measurements are used to determine the effective reflection coefficient of $S_{\mathrm{in}}$.

\subsection{Model validation}
\label{app:experimental_validation}

The model was tested with fixed oscillator
parameters and with periodic modulation.
These measurements test the microphone, loudspeaker
and acoustic responses in addition to the digital
controller checked above.

For fixed parameters, the pressure response from control microphone $M_\mathrm{c}$ to the outgoing field generated by loudspeaker $S_\mathrm{c}$ is defined as
\begin{equation}
    \mathcal Y_{\mathrm{exp}}(f)
    =\frac{\widehat p_{\mathrm{act}}^{+}(f)}
           {\widehat p_{M_\mathrm{c}}(f)}.
    \label{eq:app_measured_source_detector_response}
\end{equation}
It relates the outgoing pressure generated by $S_\mathrm{c}$ to the pressure at $M_\mathrm{c}$.
Unlike the volume-velocity admittance in the ideal
model, this pressure-to-pressure response is dimensionless.

\begin{figure}[t]
    \centering
    \includegraphics[width=\columnwidth]
        {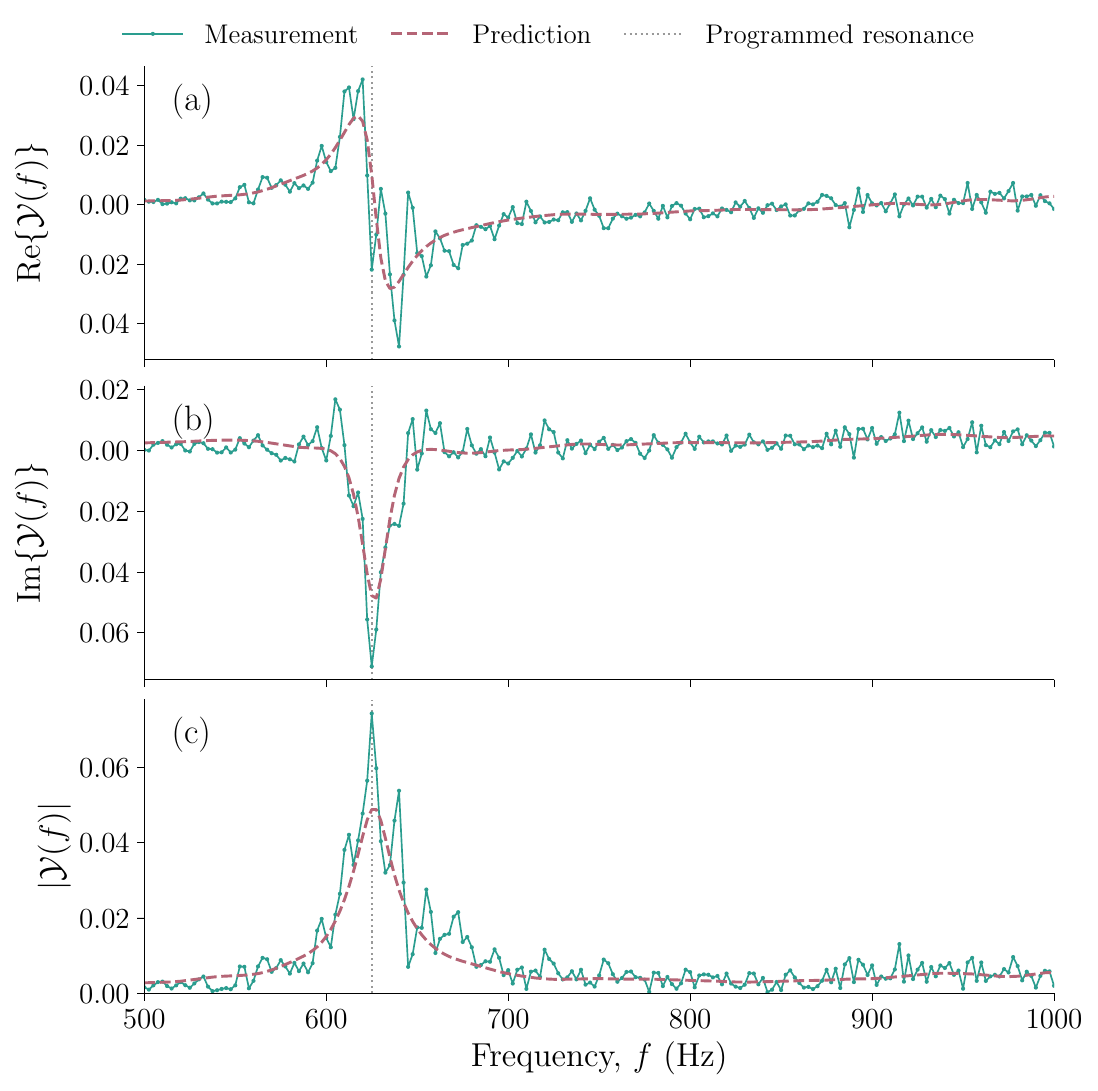}
    \caption{%
        Fixed-controller validation of the acoustic model.
        Measured and predicted
        (a) real part, (b) imaginary part and
        (c) magnitude of $\mathcal Y_{\mathrm{exp}}(f)$ are compared
        for $f_0=625~\mathrm{Hz}$,
        $\gamma=125.7~\mathrm{s}^{-1}$,
        $\alpha_{\mathrm{fw}}/(2\pi)=20~\mathrm{Hz}$,
        $G=40$ and $\tau=0.70~\mathrm{ms}$.
        This setting was excluded from the calibration fit.
        Dotted vertical lines mark the programmed
        resonance frequency.
    }
    \label{fig:app_static_complex_validation}
\end{figure}

Four fixed-controller settings were reserved for testing
and excluded from the calibration fit.
Their responses were predicted without adjusting
the model to each test measurement.
Figure~\ref{fig:app_static_complex_validation} shows
one example, comparing the real part, imaginary part
and magnitude of the response.

For the continuous-wave validation predictions, the conversion from incident pressure to control-microphone ADC amplitude is calibrated using output-off tone
measurements and used to set the external drive in the model.
The loudspeaker-to-control-microphone feedback is measured directly by applying sinusoidal DAC commands at a sequence of frequencies and recording the ADC
response. Their amplitude ratio and phase difference determine
the feedback transfer function used to predict
the continuous-wave measurements. 

The time-varying response was tested using a
$650~\mathrm{Hz}$ tone from $S_\mathrm{in}$.
The resonance frequency was varied sinusoidally
between $600$ and $700~\mathrm{Hz}$ at
$15~\mathrm{Hz}$.
The damping, input coupling and output gain remained
fixed at $\gamma=125.7~\mathrm{s}^{-1}$,
$\alpha_{\mathrm{fw}}/(2\pi)=30~\mathrm{Hz}$ and
$G=40$, with controller delay $\tau=0.70~\mathrm{ms}$.

The source amplitude is $8~\mathrm{mV}$ at the DAQ
output.
Eight recordings of duration $1.4~\mathrm{s}$ are
acquired at $20~\mathrm{kHz}$.
Spectra are evaluated over $0.25$--$1.25~\mathrm{s}$.

\begin{figure}[t]
    \centering
    \includegraphics[width=\columnwidth]
        {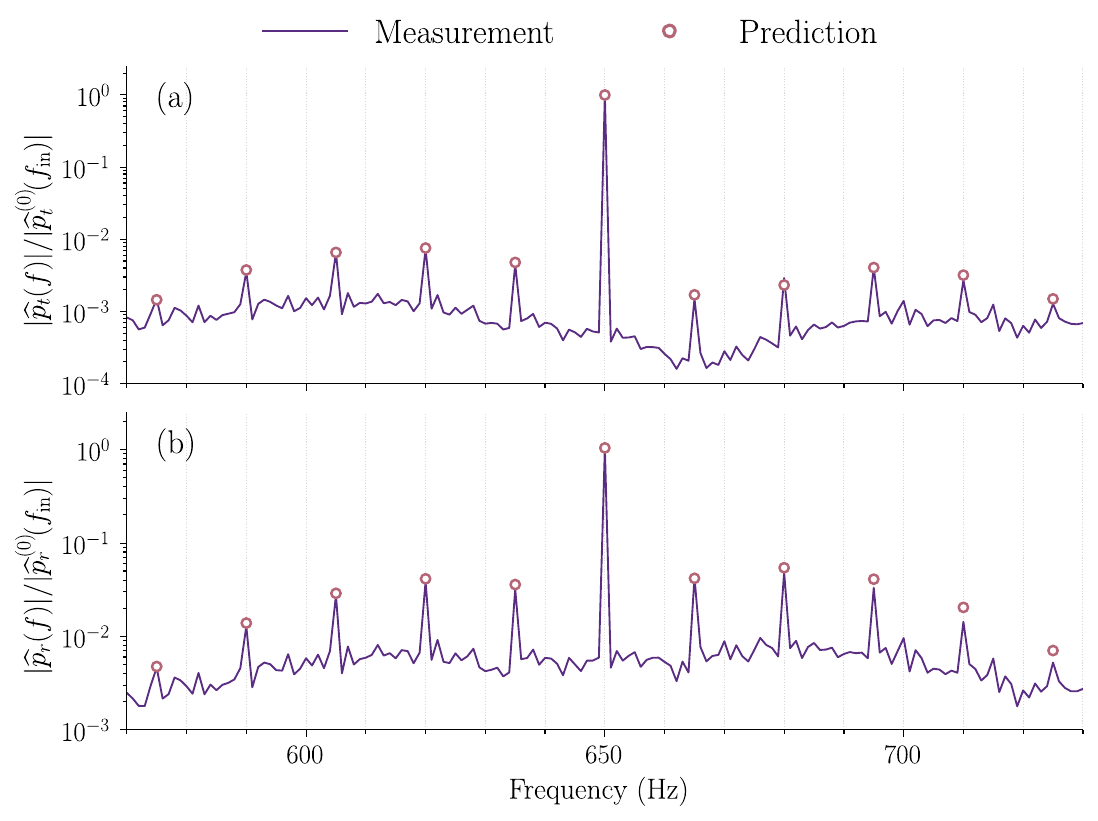}
    \caption{%
        Time-varying model validation with a
        $650~\mathrm{Hz}$ incident tone:
        (a) transmitted and (b) reflected spectra.
        The resonance frequency varies sinusoidally
        between $600$ and $700~\mathrm{Hz}$ at
        $15~\mathrm{Hz}$.
        The remaining settings are
        $\gamma=125.7~\mathrm{s}^{-1}$,
        $\alpha_{\mathrm{fw}}/(2\pi)=30~\mathrm{Hz}$,
        $G=40$ and $\tau=0.70~\mathrm{ms}$.
        Purple shows the measurements and circles
        the predicted carrier and sideband amplitudes.
        Each panel is normalised by its corresponding
        output-off carrier amplitude at
        $f_{\mathrm{in}}=650~\mathrm{Hz}$.
        Sideband orders $n=-5$ to $n=5$ are shown.
    }
    \label{fig:app_sideband_validation}
\end{figure}

Periodic modulation generates sidebands separated
from the incident frequency by integer multiples
of $15~\mathrm{Hz}$.
Figure~\ref{fig:app_sideband_validation} compares
the measured reflected and transmitted spectra
with the predicted sideband amplitudes.
The predicted amplitudes were obtained by fitting sinusoidal components at the carrier and sideband frequencies. Spectra are normalised by the corresponding output-off carrier amplitude. The measured time-varying spectra were not used to calibrate the model.

\subsection{Inverse-designed continuous-wave sideband}
\label{app:experimental_inverse_cw}

We also used inverse design to target a reflected sideband under continuous-wave excitation. For an incident frequency of $650~\mathrm{Hz}$ and modulation frequency of $20~\mathrm{Hz}$, the modulation amplitudes and phases were selected to produce a reflected amplitude at $610~\mathrm{Hz}$ equal to $0.05$ times the output-off reflected carrier amplitude. The input coupling remained fixed. This example used the chirp-calibrated forward model.

\begin{figure}[t]
    \centering
    \includegraphics[width=\columnwidth]{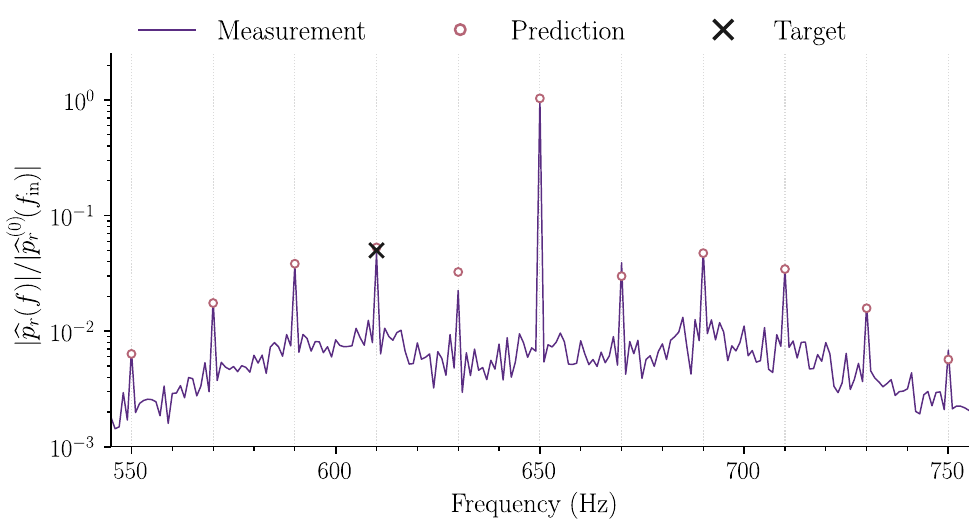}
    \caption{%
        Measured reflected spectrum (purple), predicted carrier and sideband amplitudes (circles), and target amplitude (cross). The incident and modulation frequencies are $650~\mathrm{Hz}$ and $20~\mathrm{Hz}$, respectively. Amplitudes are normalised by the corresponding output-off reflected carrier amplitude. The resonance frequency is modulated about $650~\mathrm{Hz}$ with amplitude $66.775~\mathrm{Hz}$ and phase $0.53941~\mathrm{rad}$; damping is modulated about $94.2~\mathrm{s}^{-1}$ with amplitude $52.5~\mathrm{s}^{-1}$ and phase $1.3618~\mathrm{rad}$. Both controls follow the sinusoidal convention of Eqs.~\eqref{eq:app_pulse_resonance_schedule} and \eqref{eq:app_pulse_damping_schedule}, with phases referenced to the modulation start. The remaining settings are $\alpha_{\mathrm{fw}}/(2\pi)=30~\mathrm{Hz}$, $G=40$ and $\tau=0.70~\mathrm{ms}$.
    }
    \label{fig:app_inverse_cw}
\end{figure}

Figure~\ref{fig:app_inverse_cw} compares the target with the measured spectrum and the forward prediction using the implemented controls. The selected sideband approaches the target amplitude, while the carrier remains dominant; the other spectral components were not constrained.

\subsection{Inverse-designed pulse experiment}
\label{app:experimental_inverse_pulse}

The time-dependent controls shown in Fig.~\ref{fig:experimental_pulse}(a) are obtained by inverse design within a bounded sinusoidal
control family. Unlike the prescribed-waveform construction in
the numerical example, the experimental optimisation
minimises transmitted spectral power within a
selected frequency band.

The pulse and time-dependent controls are synchronised
using an acoustic marker comprising two
$900~\mathrm{Hz}$ tone pulses with Gaussian envelopes
of width $\sigma=4~\mathrm{ms}$, separated by
$25~\mathrm{ms}$ between their centres.
The marker is emitted by $S_{\mathrm{in}}$ and detected by $M_\mathrm{c}$ only when both pulses match the expected shape and separation.
The detected first marker centre is assigned the
nominal time $20~\mathrm{ms}$, aligning the controller
clock with the emitted marker sequence.
The second marker centre occurs at $45~\mathrm{ms}$,
and the test-pulse centre at $450~\mathrm{ms}$
on the acquisition clock.
This establishes the pulse timing relative to the
time-dependent controls without relying on detection
of its weak leading edge.

The resonance frequency and damping take
sinusoidal forms,
\begin{align}
    f_0(t)
    &=f_{0,\mathrm{ref}}
      +a(t)\Delta f_0
       \sin\!\left[2\pi f_{\mathrm m}(t-t_s)+\phi_0\right],
    \label{eq:app_pulse_resonance_schedule}\\
    \gamma(t)
    &=\gamma_{\mathrm{ref}}
      +a(t)\Delta\gamma
       \sin\!\left[2\pi f_{\mathrm m}(t-t_s)+\phi_\gamma\right].
    \label{eq:app_pulse_damping_schedule}
\end{align}
Here, $a(t)$ smoothly switches the modulation on
and off to avoid abrupt parameter changes (equalling unity throughout the pulse interaction) and $t_s$ denotes the modulation start time on
the controller clock. The modulation starts at $t_s=75~\mathrm{ms}$
and ends at $1325~\mathrm{ms}$, with
$25~\mathrm{ms}$ onset and offset ramps. The reference values are
$f_{0,\mathrm{ref}}=650~\mathrm{Hz}$ and
$\gamma_{\mathrm{ref}}=94.2~\mathrm{s}^{-1}$.
The modulation frequency is fixed at $5~\mathrm{Hz}$.
The input coupling, output gain and controller delay
remain fixed at
$\alpha_{\mathrm{fw}}/(2\pi)=30~\mathrm{Hz}$,
$G=40$ and $\tau=0.70~\mathrm{ms}$.
The static comparison uses the same settings with
both modulation amplitudes set to zero.

The optimisation variables are the amplitudes
$\Delta f_0$ and $\Delta\gamma$ and phases
$\phi_0$ and $\phi_\gamma$.
The amplitudes satisfy
\begin{equation}
    0\leq\Delta f_0\leq60~\mathrm{Hz},
    \qquad
    0\leq\Delta\gamma\leq62.8~\mathrm{s}^{-1},
    \label{eq:app_pulse_control_bounds}
\end{equation}
with both phases varied over $[-\pi,\pi]$.
The bounds are chosen from preliminary tests spanning
the intended resonance and damping ranges, checking that the controller operates without DAC saturation.
They restrict the resonance frequency to the range $590$--$710~\mathrm{Hz}$ and the damping $\gamma$ to $31.4$--$157.1~\mathrm{s}^{-1}$,
keeping the damping positive throughout.

For the pulse experiment, the chirp-based model is
further calibrated against a static reference pulse
by adjusting the gain and delay of its microphone
response. This adjustment is fixed before optimisation and
is not fitted to the time-varying measurements.
During optimisation, the forward model predicts
the transmitted response for each potential set of
modulation amplitudes and phases, using the
output-off incident waveform as its input.
The spectral objective is
\begin{equation}
    J_{\mathrm{band}}
    =
    \frac{
        \displaystyle\int_{f_a}^{f_b}
        |\widehat p_t(f)|^2\,\mathrm{d}f
    }{
        \displaystyle\int_{f_a}^{f_b}
        |\widehat p_t^{(0)}(f)|^2\,\mathrm{d}f
    },
    \label{eq:app_pulse_band_objective}
\end{equation}
where $f_a=635~\mathrm{Hz}$ and
$f_b=645~\mathrm{Hz}$.
The denominator is the predicted output-off transmitted
power integrated over the same band for the same
incident waveform.
The objective minimises band-integrated power without
prescribing a particular spectral shape.
An additional penalty favours smaller modulation
amplitudes.

The amplitudes and phases are optimised within the
prescribed bounds using SciPy's differential evolution.
The resulting values are
\begin{align}
    \Delta f_0&=15.654~\mathrm{Hz},
    &\phi_0&=-1.691~\mathrm{rad},\\
    \Delta\gamma&=62.8~\mathrm{s}^{-1},
    &\phi_\gamma&=-1.333~\mathrm{rad}.
\end{align}
using the phase convention in
Eqs.~\eqref{eq:app_pulse_resonance_schedule}
and \eqref{eq:app_pulse_damping_schedule}.
The controls are fixed before acquiring the
time-varying measurements.

The pulse excitation that drives $S_{\mathrm{in}}$ is
\begin{equation}
    V_{\mathrm{src}}(t)
    =V_p a_p(t)
     \sin\!\left[2\pi f_{\mathrm{in}}(t-t_p)\right],
\end{equation}
where $V_p=8~\mathrm{mV}$ is the peak drive amplitude
at the DAQ output, $f_{\mathrm{in}}=650~\mathrm{Hz}$,
and $a_p(t)$ is a unit-peak Hann envelope of duration
$50~\mathrm{ms}$ centred at $t_p=0.45~\mathrm{s}$
on the acquisition clock.

Ten repeated measurements are recorded, each lasting
$1.4~\mathrm{s}$ and sampled at $20~\mathrm{kHz}$.
Separate output-off and static reference measurements
are acquired, combining recordings taken at the
beginning and end of each reference acquisition.

Microphone calibration and wave decomposition are applied to each repeat over $500$--$1000~\mathrm{Hz}$. The reconstructed pressure waveforms are averaged for display, while spectral powers are calculated for each repeat before averaging. The displayed time origin is the rising edge of the output-off incident-pressure envelope reaching $5\%$ of its peak. Fourier analysis uses the interval $0.300$--$0.700~\mathrm{s}$ on the acquisition clock, corresponding to approximately $-135$ to $265~\mathrm{ms}$ on the displayed time axis, without additional windowing. Measured and predicted power spectra are normalised by their respective output-off references. For the displayed spectral ratios, the numerator and denominator are separately smoothed using a Gaussian kernel with $\sigma_f=1.5~\mathrm{Hz}$.